\documentclass[twocolumn]{aastex631}
\usepackage{newtxtext,amsfonts}

\usepackage[T1]{fontenc}

\DeclareRobustCommand{\VAN}[3]{#2}
\let\VANthebibliography\thebibliography
\def\thebibliography{\DeclareRobustCommand{\VAN}[3]{##3}\VANthebibliography}

\usepackage{graphicx}	
\usepackage{amsmath}	
\usepackage{float}
\usepackage[autopunct=true]{csquotes}
\usepackage{stfloats}
\usepackage{cuted}
\graphicspath{{./}{figures/}}

\begin{document}

\newcommand{\GIZMO}{{\small GIZMO }}
\newcommand{\SF}{{\small STARFORGE }}

\newcommand{\gizmourl}{\href{http://www.tapir.caltech.edu/~phopkins/Site/GIZMO.html}{\url{http://www.tapir.caltech.edu/~phopkins/Site/GIZMO.html}}}

\newcommand{\datastatement}[1]{\begin{small}\section*{Data Availability Statement}\end{small}{\noindent #1}\vspace{5pt}}
\newcommand{\microGauss}{\mu{\rm G}}
\newcommand{\Bangle}{\theta_{B}}
\newcommand{\Alf}{{Alfv\'en}}
\newcommand{\BV}{Brunt-V\"ais\"al\"a}
\newcommand{\fref}[1]{Fig.~\ref{#1}}
\newcommand{\sref}[1]{\S~\ref{#1}}
\newcommand{\aref}[1]{App.~\ref{#1}}
\newcommand{\tref}[1]{Table~\ref{#1}}

\def\lesssimA#1#2{\mathrel{\vcenter{\offinterlineskip%
    \ialign{\hfil##\hfil\cr$#1<$\cr$#1\sim$\cr}%
}}}

\def\lesssim{\mathpalette\lesssimA{}}

\def\approxprop{\mathpalette\app\relax}

\title{Circumstellar Disk Depletion Despite Continued Streamer Infall in Ideal MHD}
\shorttitle{Disk Depletion Despite Streamer Infall}
\correspondingauthor{Nadine H.~Soliman}
\email{nsoliman@ias.edu}
\author[0000-0002-6810-1110]{Nadine H.~Soliman}
\affiliation{School of Natural Sciences, Institute for Advanced Study, Princeton, NJ 08540, USA}
\author[0000-0003-3729-1684]{Philip F.~Hopkins}
\affiliation{TAPIR, Mailcode 350-17, California Institute of Technology, Pasadena, CA 91125, USA}

\shortauthors{Soliman et al.}

\begin{abstract}
Using a high-resolution, ideal magnetohydrodynamic (MHD) STARFORGE simulation, we follow the formation of a solar-mass protostar and its circumstellar disk from molecular cloud scales ($3\,\mathrm{pc}$) down to sub-au resolution ($\sim0.1\,\mathrm{au}$). We track the system for $\sim110\,\mathrm{kyr}$ after sink formation and resolve disk evolution over the final $\sim40\,\mathrm{kyr}$. During this latter period, streamers continually feed a compact, low-mass disk ($R_{\mathrm{disk}}\sim20\text{--}80\,\mathrm{au}$; $M_{\mathrm{disk}}/M_\star\sim10^{-3}\text{--}10^{-2}$) and drive strong turbulence at the disk--envelope interface. The disk mass varies by up to two orders of magnitude and its radius by factors of a few, while stellar accretion remains comparatively steady. Infall-driven turbulence keeps the magnetic field disordered, limiting toroidal winding. A flattened relation between magnetic field strength and density is consistent with turbulent magnetic transport that is efficient relative to gas inflow. Under these conditions, a rotationally supported disk persists for $\sim20\,\mathrm{kyr}$ despite the assumption of ideal MHD. This phase ends when magnetic field fluctuations near the disk weaken and the inner field becomes more ordered. The mean Maxwell stress in the dense midplane then strengthens, the characteristic transport timescale falls to a few orbits, and the disk loses an order of magnitude in mass within $\lesssim1\,\mathrm{kyr}$. The disk mass does not recover during the final $20\,\mathrm{kyr}$, despite ongoing infall. These results suggest that infall-driven turbulence can temporarily mitigate the ideal-MHD magnetic braking catastrophe but cannot prevent disk depletion once ordered magnetic stresses develop.
\end{abstract}


\section{Introduction} \label{sec:intro}

Star formation is a multiscale process in which molecular clouds fragment into filaments, clumps, and cores under the combined influence of gravity, turbulence, and magnetic fields \citep[e.g.,][]{McKee2007, Krumholz2014, Hennebelle2019, maclow:2004.turbulence.review, Andre2014, Federrath2016}. The subsequent collapse produces protostars surrounded by circumstellar disks that mediate the transport of mass and angular momentum onto the star and set the initial conditions for planet formation \citep[e.g.,][]{Shakura1973, LyndenBell1974, Hartmann2016, Armitage2011, Andrews2020}. Classical models of gravitational collapse provide simple scaling relations for infall and disk assembly \citep[e.g.,][]{Larson1969, Shu1977, Terebey1984}, but their assumptions of spherical symmetry and ordered motion do not capture the anisotropic structure and time-dependent accretion flows found in star-forming environments.

Interferometric observations reveal streamer-like inflows connecting larger-scale filaments to protostellar envelopes and disks across a range of evolutionary stages \citep[e.g.,][]{Pineda2020, ValdiviaMena2022, Garufi2022, Pineda2023, flores:2023.streamers, hsieh:2023.streamers, podio:2024.streamers}. These structures can deliver material from $10^{3}$--$10^{4}$ au scales onto the protostellar environment long after the initial core collapse, providing a continuous source of mass and angular momentum \citep[e.g.,][]{Kuffmeier2020, Kuffmeier2021}. Thus, the disk's size, kinematics, and orientation can continue to change as the system evolves, rather than being set entirely by the core's initial conditions.

Magnetic braking introduces an additional challenge to disk formation. During collapse, magnetic torques can efficiently remove angular momentum from disk-forming gas, strongly suppressing rotationally supported disks \citep[e.g.,][]{allen2003collapse, galli2006gravitational, Mellon2008}. Proposed ways to weaken braking include non-ideal magnetohydrodynamic (MHD) effects, which allow magnetic flux to move relative to dense gas \citep[e.g.,][]{Wurster2018a, Lebreuilly2021, Hennebelle2020, Mayer2024, ahmad:2025.nimhd}, and turbulence, which can disrupt coherent field geometries and may promote effective magnetic transport \citep[e.g.,][]{SantosLima2012, SantosLima2013, Seifried2012, Seifried2013, Lam2019}. Misalignment between the magnetic field and the rotation axis can also reduce braking efficiency \citep[e.g.,][]{Joos2012}. In simulations of massive cores, \citet{HeRicotti2025} also find that cancellation between magnetic stresses of opposite signs weakens braking and permits large disks to form in ideal MHD.

These processes, however, are not purely local to the disk. Magnetic-field geometry, turbulence, and angular momentum are inherited, at least in part, from the broader cloud-scale flow. Capturing this coupling between scales remains numerically challenging. Cloud-scale simulations often cannot resolve protostellar disks \citep[e.g.,][]{Padoan2020, starforge.fullphysics}. Simulations focused on individual collapsing cores can resolve disk formation, but usually exclude continued infall from the surrounding cloud \citep[e.g.,][]{Joos2012, Ahmad2024}.

Recent zoom simulations show that young disks remain dynamically connected to their parent clouds. \citet{Kuffmeier2017, Kuffmeier2018} used ideal-MHD simulations of a $(40\,\mathrm{pc})^3$ giant molecular cloud to follow solar-type protostars for $\sim100\,\mathrm{kyr}$ at $\Delta x\sim2\,\mathrm{au}$ resolution. They found that disk growth depends strongly on heterogeneous inflows from the surrounding cloud. This feeding continues beyond the initial collapse and can supply substantial additional angular momentum \citep{Kuffmeier2023}. Continued infall also replenishes disk material, while massive streamer encounters can truncate and restructure disks \citep{GranzowHolm2026}.

Magnetic coupling and turbulence also affect disk formation and early evolution. \citet{Lebreuilly2021} simulated magnetized $10^3\,M_\odot$ clumps with ambipolar diffusion at $\sim1\,\mathrm{au}$ resolution and found that magnetic flux redistribution facilitates compact disk formation. \citet{YangFederrath2025} followed early disk assembly at $0.63\,\mathrm{au}$ resolution, finding supersonic turbulence within the disk, episodic accretion, and intermittent magnetic field amplification.

These studies highlight two key requirements for modeling circumstellar disks. First, simulations must span long enough timescales to capture repeated streamer-accretion events and the cumulative delivery of mass and angular momentum well beyond the initial collapse \citep[e.g.,][]{Kuffmeier2023, Kuffmeier2024}. Second, they must resolve the turbulent fluctuations that regulate magnetic transport within the disk \citep[e.g.,][]{Kuffmeier2018, YangFederrath2025}. In particular, the effective magnetic diffusivity and the resulting Maxwell and Reynolds stresses depend directly on small-scale flow structure, as insufficient resolution can artificially damp turbulence and bias stress magnitudes \citep[e.g.,][]{Kuffmeier2018, YangFederrath2025}. Together, these requirements motivate a cloud-to-disk simulation that follows the changing circumstellar environment at high resolution.

In this work, we use the {\small STARFORGE} framework \cite{grudic:starforge.methods} to follow the collapse of a $2000\,M_\odot$, turbulent, magnetized cloud with a radius of $3\,\mathrm{pc}$. Using hierarchical particle splitting, we achieve a spatial resolution of $\sim0.1\,\mathrm{au}$ in the dense disk. This setup preserves the cloud-scale origin of the turbulent and magnetic structure while resolving the circumstellar disk over extended timescales.

We focus on the ideal-MHD regime. Within this regime, we address two questions. First, under what conditions can a compact protostellar disk form and persist? Second, how does continued streamer-fed accretion, including its supply of mass and angular momentum and its role in driving turbulence, shape the disk's structure, magnetic field, and evolution?

This paper is organized as follows. In \S\ref{sec:meth}, we describe the numerical methods and initial conditions. In \S\ref{sec:res}, we present the evolution of the protostellar disk and its surrounding environment, focusing on the gas dynamics, magnetic-field structure, and angular-momentum transport. We compare our results with previous multiscale simulations and discuss their implications in \S\ref{sec:simcompare}, followed by the model limitations in \S\ref{sec:caveats}. We summarize our conclusions in \S\ref{sec:conc}.

\section{Methods}

\label{sec:meth}
\subsection{Overview \&\ Basic Physics}
\label{sec:methods:overview}
We perform an MHD simulation using the {\small STARFORGE} framework and the {\small GIZMO} code \citep{hopkins:gizmo}. We adopt the numerical methods and physics modules described in \citet{grudic:starforge.methods}, with the modifications detailed below. In particular, we omit explicit radiation transport, protostellar radiative feedback, and the sub-grid stellar jet and wind modules.

\subsection{Hydrodynamics, Gravity, and Magnetohydrodynamics}

The ideal MHD equations are evolved according to the Meshless Finite Mass (MFM) Lagrangian scheme outlined in \citet{hopkins:gizmo.mhd}. To maintain the $\nabla\cdot\mathbf{B}=0$ constraint with high accuracy, the divergence errors are cleaned using the constrained-gradient divergence cleaning method described in \citet{hopkins:cg.mhd.gizmo}. Gravitational forces are computed using a hierarchical tree solver with fully conservative softening that scales dynamically with the local gas resolution \citep{hopkins:tidal.softening, grudic:2021.accelerating.hydro.with.adaptive.force.updates}, ensuring consistency between the hydrodynamic and gravitational force resolutions.

\subsection{Gas Thermodynamics and Chemistry}
\label{sec:methods:thermo}

Star and disk formation require a detailed treatment of the gas thermal structure. We integrate radiative cooling and thermochemistry with the MHD solver following \citet{grudic:starforge.methods, hopkins:2023.thermo}. The thermal model includes atomic, molecular, metal-line, and dust cooling, cosmic-ray and photoelectric heating, and dust--gas energy exchange \citep{hopkins:2018fire2, hopkins:2023.thermo, wiersma2009}. We adopt an interstellar radiation field following \citet{draine1978} normalized to $1.7\,G_0$, with local attenuation estimated using TreeCol \citep{clark:2012.treecol}, and a self-shielded metagalactic UV background \citep{faucher2020, rahmati2013shielding}. The model follows non-equilibrium H$_2$ chemistry and a variable adiabatic index that accounts for molecular excitation and dissociation. At high densities, cooling is limited by the optically thick slab-photosphere bound of \citet{rafikov:2007.cooling.opticallythick}.

Specifically, we treat each gas element as material embedded in a plane-parallel atmosphere and limit the net microphysical heating/cooling coefficient according to $|\Lambda_{\rm net}|\leq\Lambda_{\rm BB}=\sigma_{\rm SB}T^4\,(2.3m_{\rm p})/[\Sigma_{\rm eff}\,n_{\rm H}\,(1+\tau_{\rm eff})]$, where the volumetric heating/cooling rate is $n_{\rm H}^2\Lambda_{\rm net}$, $T$ is the local gas temperature, $n_{\rm H}$ is the hydrogen number density, $m_{\rm p}$ is the proton mass, and $\sigma_{\rm SB}$ is the Stefan--Boltzmann constant. The optical depth is $\tau_{\rm eff}=\kappa_{\rm eff}\Sigma_{\rm eff}$, where $\Sigma_{\rm eff}$ is the effective gas mass column estimated using TreeCol. Below $1500\,{\rm K}$, the dust contribution to the opacity follows $\kappa_{\rm dust}=\min[10^{-3}(T/{\rm K})^2,5]\,{\rm cm^2\,g^{-1}}$, with a minimum effective opacity of $0.1\,{\rm cm^2\,g^{-1}}$.

We do not include irradiation from the protostar or unresolved inner accretion flow. The implications of this omission for the disk thermal structure are discussed in \S\ref{sec:caveats}.

\subsection{Star Formation and Sink Particles}

Sink particles form at local density maxima where the gas flow is converging, the gas is gravitationally bound after accounting for thermal, kinetic, and magnetic support, and the tidal field is fully compressive. The local free-fall time must also be shorter than the tidal or orbital timescale associated with any neighboring sink \citep{grudic:starforge.methods}.

During accretion, the mass and momentum of accreted cells are transferred to the sink particle, after which the cells are removed from the domain. The magnetic flux associated with the accreted cells is neither added to the sink nor redistributed to neighboring cells. Any $\nabla\cdot\mathbf{B}$ errors introduced by cell deletion are controlled by the constrained-gradient divergence-cleaning scheme \citep{hopkins:cg.mhd.gizmo}.

\subsection{Resolution Strategy and Zoom-in Refinement}

\begin{figure}
\centering    
\includegraphics[width=\linewidth]{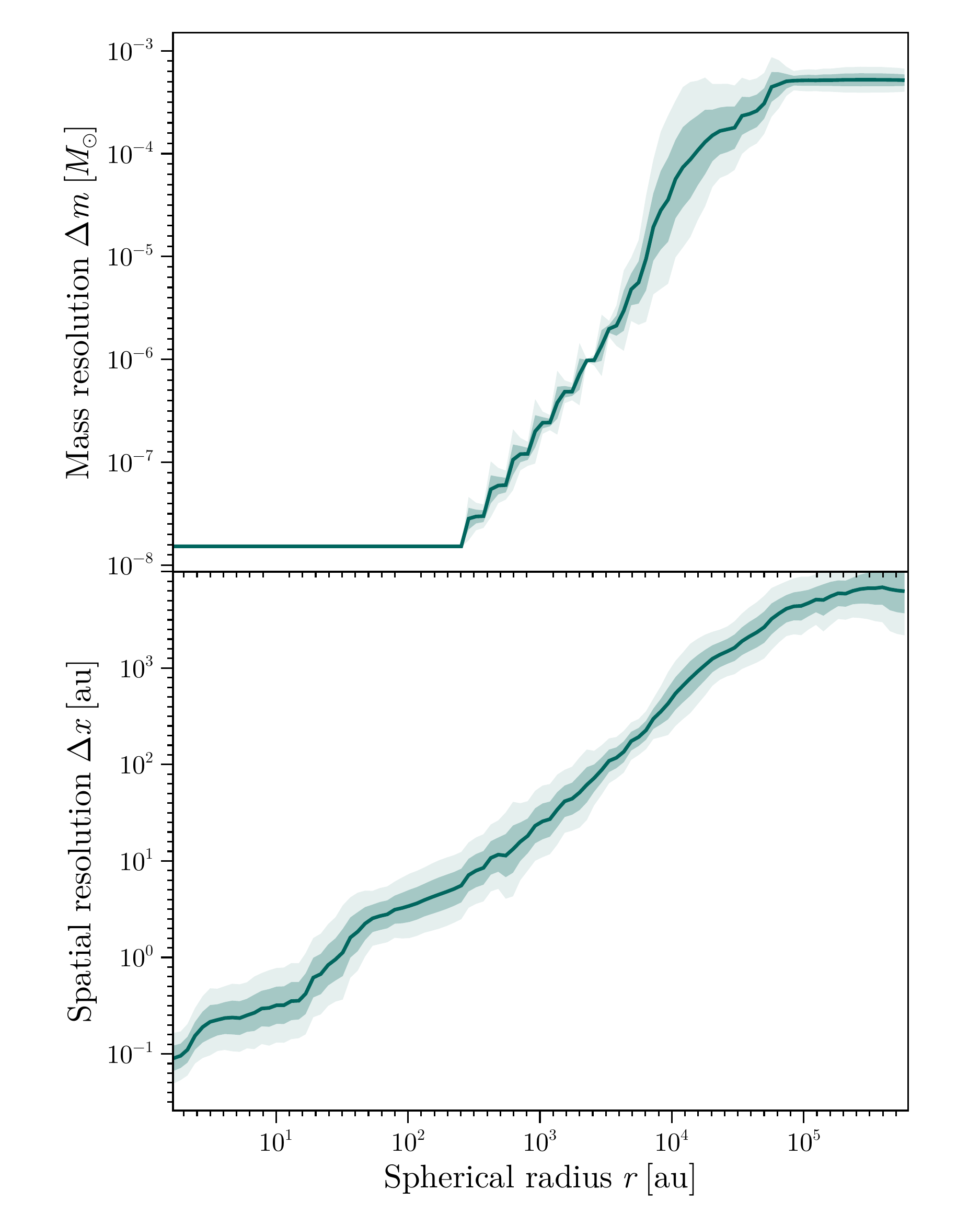}
    \caption{Mass and spatial resolution of the simulation. The particle splitting strategy spans nearly five orders of magnitude in mass, ranging from a coarse resolution of $\Delta m \sim 10^{-3}\,M_\odot$ down to $\sim 10^{-8}\,M_\odot$. This corresponds to spatial resolutions spanning from $\Delta x \sim 10^4\text{ au}$ on cloud scales down to $\Delta x \sim 0.1\text{ au}$ in the dense disk regions. Because the refinement criteria are mass-based, the effective spatial resolution varies dynamically with the local cell density as $\Delta x\sim(\Delta m/\rho)^{1/3}$. }
    \label{fig:resol}
\end{figure}
We connect the molecular-cloud and disk scales using super-Lagrangian particle splitting \citep{angles-alcazar:particle.splitting, hopkins:forgedinfire1}, progressively refining gas around the protostar. The cloud initially evolves at a gas mass resolution of $\Delta m\sim10^{-3}\,M_\odot$. We target the first protostar to form in the cloud. No additional protostars form during the simulated interval, so the disk evolves without perturbations from stellar companions.

The target gas mass follows a radial profile $m_{\rm target}\propto r^{p(t)}$, bounded by the imposed mass-resolution limits. To limit numerical transient effects, $p(t)$ increases linearly from zero to $2.4$ between approximately $23$ and $111\,\mathrm{kyr}$ after sink formation. The finest target mass is $\Delta m=10^{-8}\,M_\odot$, with the region assigned this resolution expanding outward and encompassing the inner $100\,\mathrm{au}$ by approximately $78\,\mathrm{kyr}$. The corresponding spatial resolution depends on local density, $\Delta x\sim(\Delta m/\rho)^{1/3}$, and reaches approximately $0.1\,\mathrm{au}$ in the dense inner disk. Figure~\ref{fig:resol} shows the mass and spatial resolution at $t=86\,\mathrm{kyr}$.

The sink radius is initially $\sim 18\,\mathrm{au}$ and is reduced to $1\,\mathrm{au}$ at $t\sim72\,\mathrm{kyr}$, when $M_\star\sim0.7\,M_\odot$. We then follow the system for a further $\sim 40\,\mathrm{kyr}$. All disk, stress, and magnetic-structure results presented below refer to this interval.

\subsection{Initial Conditions}
\label{sec:methods:ics}
We consider an initially uniform-density molecular cloud with mass $M_{\rm cloud}=2\times10^3\,M_\odot$ and radius $R=3\,\mathrm{pc}$, giving a mean surface density $\Sigma\sim70\,M_\odot\,\mathrm{pc}^{-2}$ and a mean-density free-fall time $t_{\rm ff}\sim1.9\,\mathrm{Myr}$. The cloud begins at $T_0=10\,\mathrm{K}$ in a $30\,\mathrm{pc}$ periodic box, surrounded by an ambient medium at $10^{-3}$ times the cloud density. Its Gaussian random velocity field has power spectrum $E_k\propto k^{-2}$ \citep{ostriker2001}, normalized to $\alpha_{\rm turb}=5\sigma^2R/(3GM_{\rm cloud})=2$, where $\sigma$ is the three-dimensional velocity dispersion, corresponding to an initial sonic Mach number $\mathcal{M}\sim9$. The initial magnetic field is uniform and directed along $z$, with strength $B_0=7.2\,\mu\mathrm{G}$. This corresponds to a normalized mass-to-flux ratio $\mu=3.3$, adopting $\mu\equiv(M_{\rm cloud}/\Phi)/(M/\Phi)_{\rm crit}$, $\Phi=\pi R^2B_0$, and $(M/\Phi)_{\rm crit}=(2\pi\sqrt{G})^{-1}$.

\section{Results}
\label{sec:res}

\subsection{Global Morphology}
\label{sec:global_morph}
\begin{figure*}
    \centering
     \includegraphics[width=\linewidth]{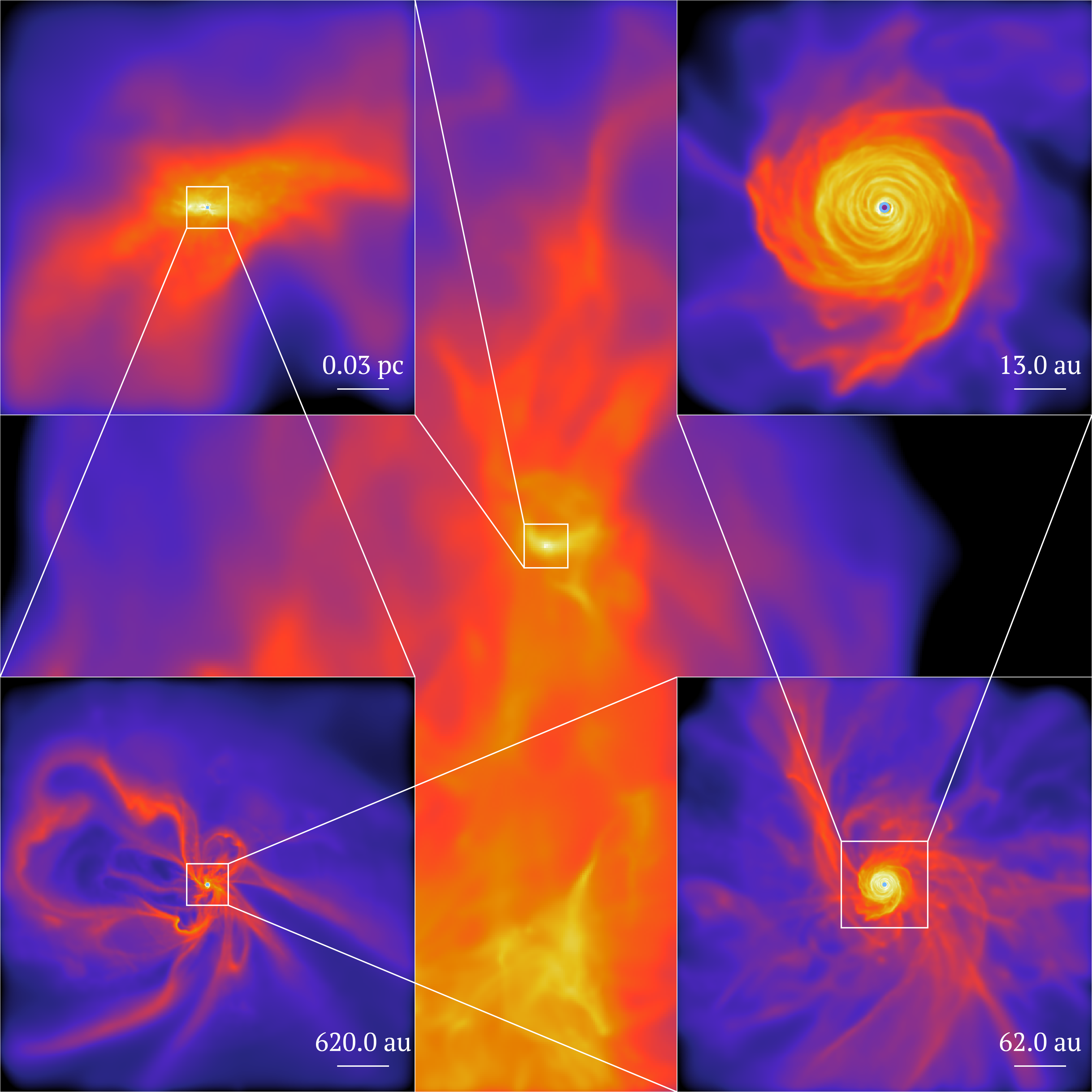}
    \caption{Logarithmic projections of the gas surface density, zooming from a giant molecular cloud in the main panel to the inner circumstellar environment. This shows the morphology of the system at $t=86$ kyr, when the central star has reached a mass of $0.8 \,M_\odot$. The zoom sequence resolves filamentary structure, infalling streams, and asymmetric accretion onto a compact disk with spiral arms.}
    \label{fig:zooms-1}
\end{figure*}

\begin{figure*}
    \centering
\includegraphics[width=0.8\linewidth]{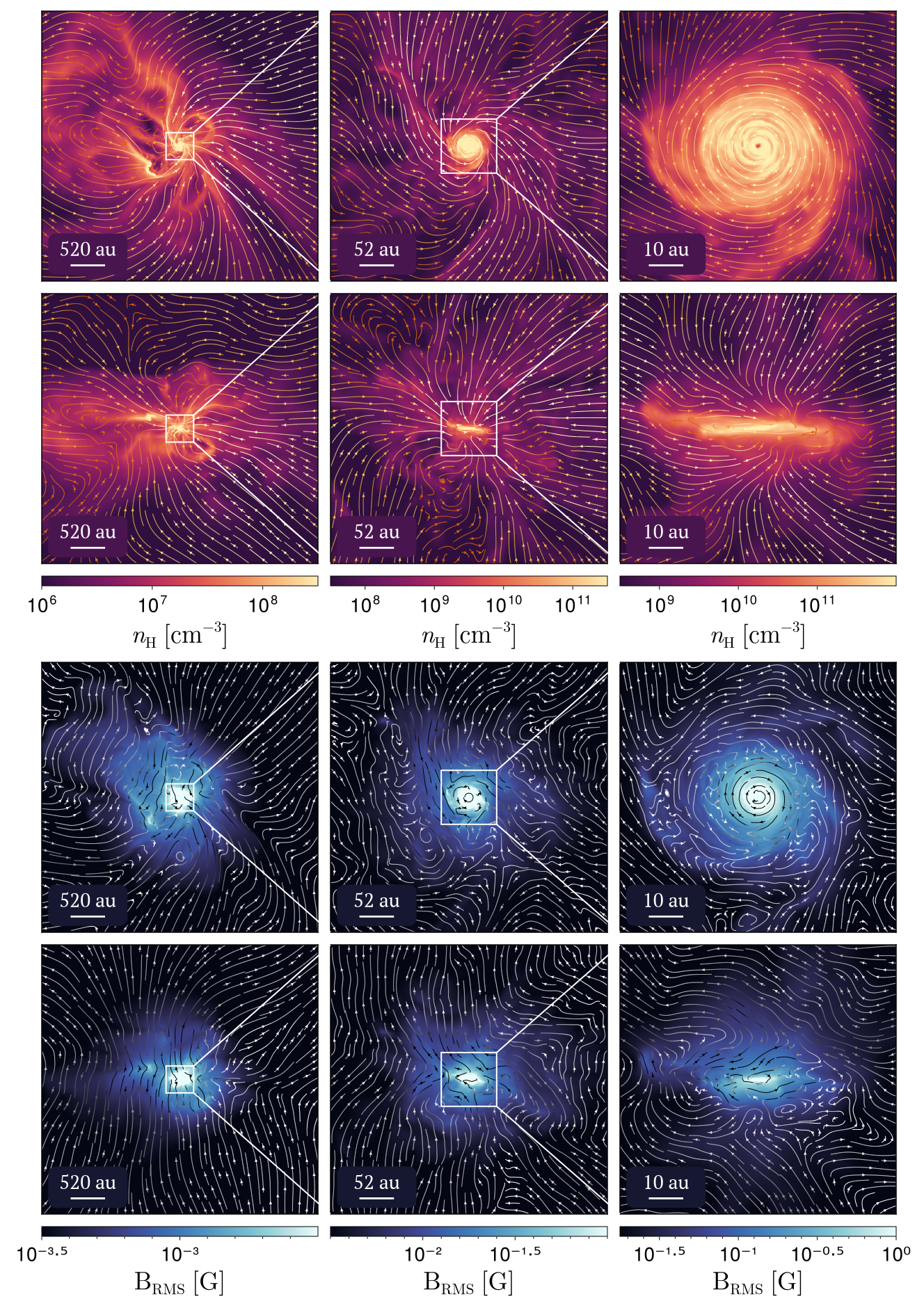}
    \caption{Mass-weighted mean gas density $\langle\rho\rangle_m$ (rows 1 and 2) with in-plane velocity streamlines, and root-mean-square magnetic field strength $B_{\rm rms}$ (rows 3 and 4) with in-plane magnetic field streamlines. Face-on (rows 1 and 3) and edge-on (rows 2 and 4) projections are shown across three increasing zoom levels (left to right), with each local frame rotated to align with the net gas angular momentum vector. The large-scale environment shows signatures of magnetic bubbles, transitioning at $r \lesssim 50 \, \mathrm{au}$ into a rotationally supported disk. The magnetic field is tangled in the envelope but transitions within the disk to a predominantly toroidal orientation, reaching a midplane strength of $B_{\rm rms}\sim1 \,\mathrm{G}$.}
    \label{fig:zooms-2}
\end{figure*}

\begin{figure*}
    \centering
\includegraphics[width=0.8\linewidth]{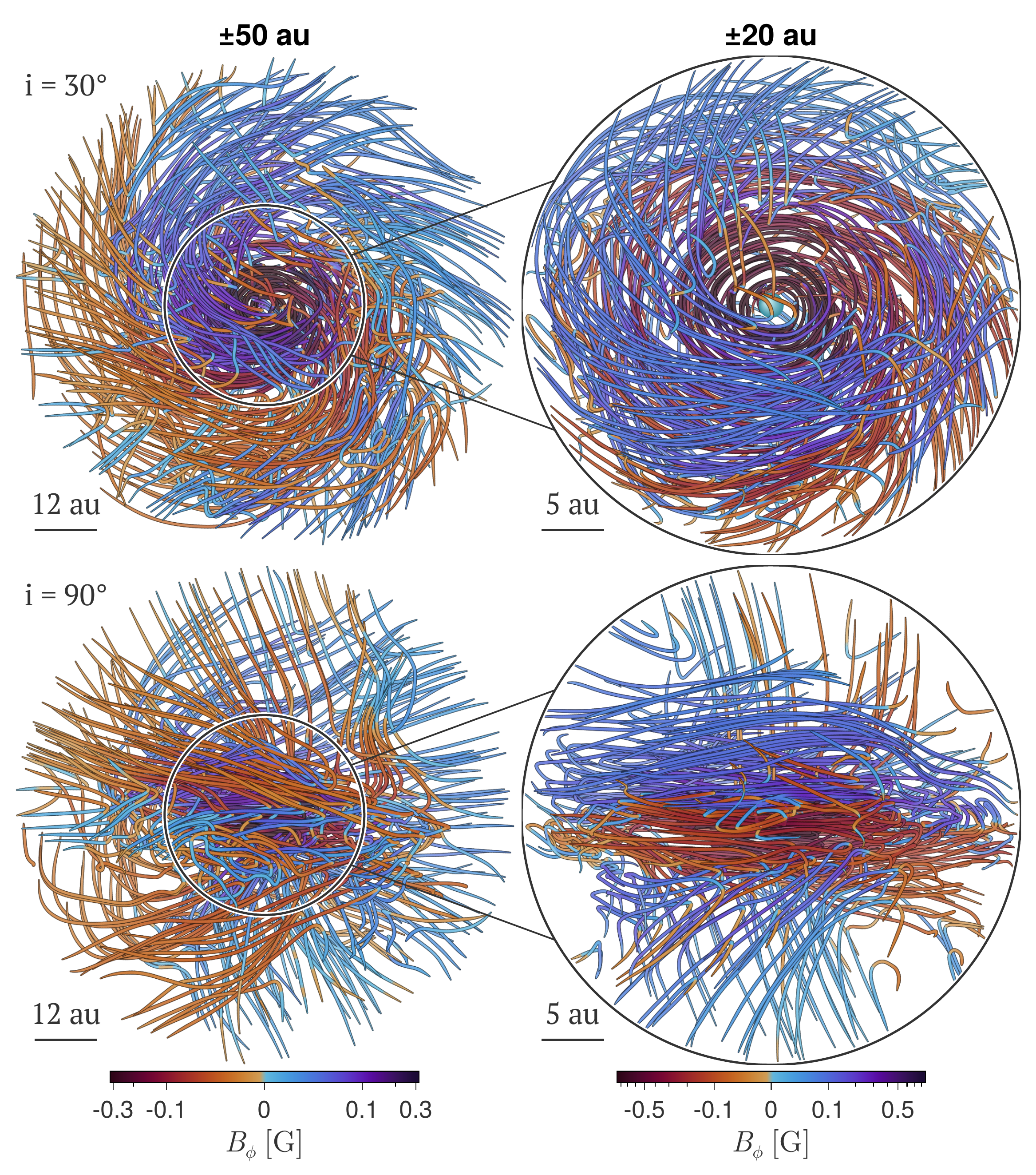}
    \caption{Streamlines of the volume-weighted mean magnetic field $\langle\mathbf B\rangle_V$, colored by the signed toroidal component $B_\phi$, at viewing inclinations $i=30^\circ$ (top) and $i=90^\circ$ (bottom). Left panels show the large-scale field ($\pm50\,\mathrm{au}$); right panels zoom on the inner disk ($\pm20\,\mathrm{au}$), with the black circle marking the zoom region.}
    \label{fig:mag3d}
\end{figure*}

Figures~\ref{fig:zooms-1}, \ref{fig:zooms-2} and \ref{fig:mag3d} show the gas density and magnetic-field morphologies, tracing the collapse from the parent molecular cloud down to the circumstellar disk. The protostar forms within a dense, highly non-spherical core fed by large-scale infalling streams. At $10^2\text{--}10^3 \,\mathrm{au}$, the accretion flow reorganizes into non-axisymmetric arcs, with magnetic loops wrapping around low-density, magnetically dominated bubbles. This morphology is consistent with the magnetic interchange instability \citep[e.g.,][]{ZhaoLi2011, krasnopolsky2012protostellar, machida2020different}. In regions of strong magnetic fields, magnetic pressure opposes gravitational infall, allowing strongly magnetized, low-density gas to expand buoyantly outward while weakly magnetized, denser material continues to fall inward. This process channels envelope accretion into alternating dense filaments and magnetically dominated voids. The resulting structure appears extended in face-on projections and flattened edge-on, forming a pseudo-disk that is not rotationally supported. The flattening reflects preferential collapse along magnetic field lines, which become pinched into a classic hourglass geometry \citep{Galli1993, tomisaka2002collapse}.

Within $R \lesssim 50\,\mathrm{au}$, material settles into a rotationally supported disk with spiral arms and two prominent streams. The disk sustains strong midplane magnetic fields, with $|\mathbf{B}|_{\rm rms}\sim0.1\text{--}1 \,\mathrm{G}$. Although the magnetic field is tangled in the envelope, differential shear produces a predominantly toroidal geometry in the inner disk. 

Face-on, the inner disk develops multiple, tightly wound spiral arms that are strongly asymmetric and non-stationary. Dense streamers from different azimuths feed directly into these arm ridges at $R \sim 20\text{--}80~\mathrm{au}$. As this material is advected inward, the arm ridges become increasingly wound and tightly packed, producing a compact, filamentary central region on scales of $\sim 10\text{--}20~\mathrm{au}$ where infalling flows intersect and circularize. 

To assess whether this substructure is driven by self-gravity, we compute the thermal Toomre parameter, $Q\equiv c_s\kappa/(\pi G\Sigma)$, in cylindrical annuli, where $G$ is the gravitational constant, $c_s$ is the thermal sound speed, $\Sigma$ is the gas surface density, and $\kappa=\Omega_{\rm K}=(GM_\star/R^3)^{1/2}$ is the Keplerian epicyclic frequency. We find $Q\gtrsim10$ at all radii within the disk. The disk is therefore far from the gravitationally unstable regime required for self-gravitating spiral modes to grow. Together with the direct morphological connection between the envelope streamers and arm ridges, this supports interpreting the spirals as streamer-fed density enhancements rather than self-gravitating spiral modes.

\subsection{Infall and Kinematics}
\label{sec:velocity_structure}

\begin{figure*}
\centering
\includegraphics[width=\linewidth]{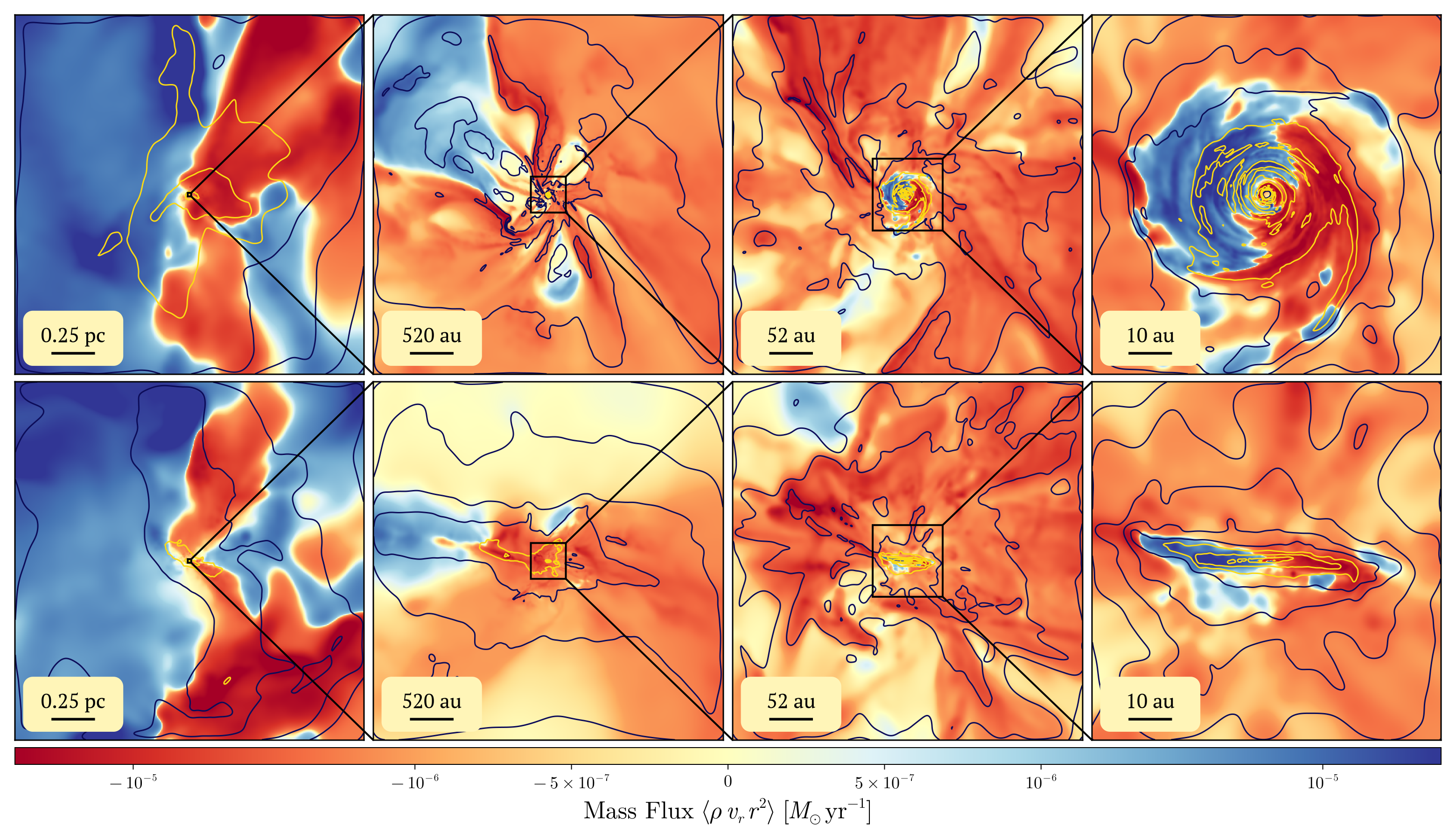}
\caption{Face-on (top) and edge-on (bottom) mass-weighted projections of the spherical radial mass flux, $\langle\rho\,v_r\,r^{2}\rangle_m$, at $t=86\,\mathrm{kyr}$, aligned with the inner-disk angular momentum vector. Red denotes infall ($v_r<0$) and blue denotes outflow. Contours show projected surface density in $0.5\,\mathrm{dex}$ steps. Infall is strongly anisotropic across scales. A large-scale filament feeds the core, which fragments into turbulent substructure and discrete accretion streams that supply the disk both coplanarly and from high latitudes. Within the inner disk, the flux shows non-axisymmetric inward and outward motions consistent with eccentric orbits. No resolved large-scale disk wind or collimated jet is present at this epoch.}
\label{fig:v_spatial}
\end{figure*}

The radial mass flux in Figure~\ref{fig:v_spatial} confirms that the filamentary structure seen in density also carries the inflow. On parsec scales, mass flows toward the core along the elongated cloud filament. Within the core, the inflow breaks into turbulent substructure, and by envelope scales ($r \lesssim 500\,\rm{au}$) it is concentrated into a few dense accretion channels that dominate the mass-weighted flux onto the disk. 

The edge-on projections show that these channels are three-dimensional. Some streams arrive close to the disk plane, while others fall in obliquely from high vertical latitudes and deposit mass, angular momentum, and kinetic energy directly onto the upper and lower disk surfaces rather than at the disk edge. Within the disk ($R \lesssim 50\,\mathrm{au}$), the face-on map shows a non-axisymmetric pattern of mirrored inward and outward motions, consistent with mild orbital eccentricity, for which we measure $\langle e\rangle_m \sim 0.15$. Throughout this paper, $\langle\cdot\rangle_m$ and $\langle\cdot\rangle_V$ denote mass-weighted and volume-weighted averages, respectively.

We do not detect a resolved magnetocentrifugal disk wind or collimated bipolar jet. Outward gas motions are instead confined to the low-density, magnetically dominated cavities. Although the field is pinched into an hourglass on pseudo-disk scales, it is tangled and disordered near the disk ($R \lesssim 50\,\mathrm{au}$), lacking the coherent geometry required for magnetocentrifugal acceleration. As discussed in Section~\ref{sec:caveats}, this suppression may be partly numerical.


\subsection{Evolution of Disk Properties}
\label{sec:time_evo}

\begin{figure}
    \centering
\includegraphics[width=\linewidth]{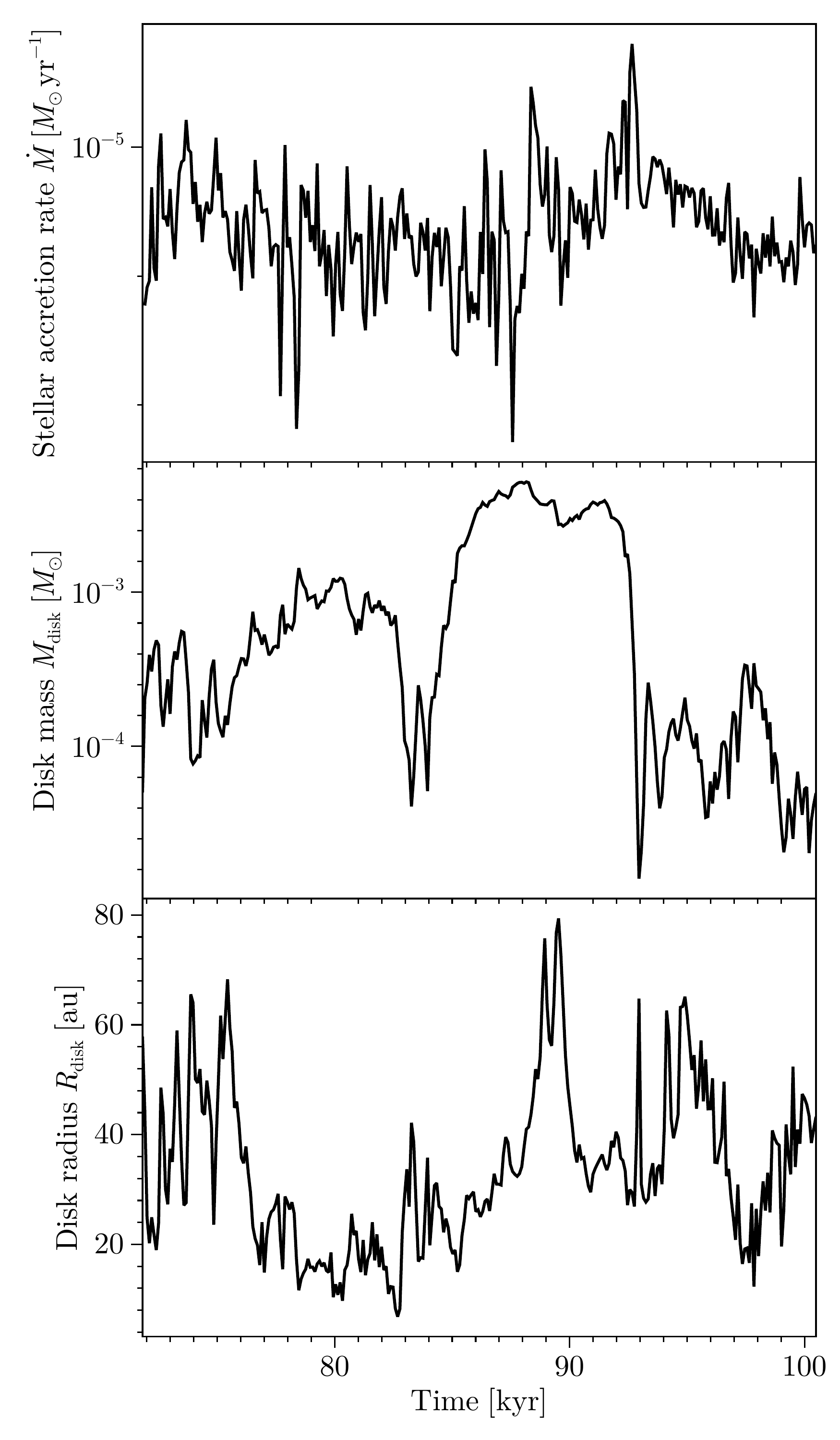}
\caption{Time evolution of stellar and disk properties from 72 to 112 kyr after sink particle formation. \emph{Top:} The stellar mass accretion rate $\dot{M}_\star$, averaged over 0.1 kyr intervals, remains relatively stable and varies by only factors of a few. \emph{Middle:} The disk mass $M_{\rm disk}$, computed for gas satisfying $v_\phi > 0.7\,v_{\rm Kep}$ and $n_{\rm H} > 10^9\,{\rm cm}^{-3}$, fluctuates by up to two orders of magnitude across this interval. \emph{Bottom:} The characteristic disk radius $R_{\rm disk}$, defined as the cylindrical radius enclosing 90\% of the selected disk mass, typically ranges from $\sim20$ to $80\,\mathrm{au}$.}
    \label{fig:time_evo}
\end{figure}

To examine how the non-axisymmetric structure of the infalling material relates to disk evolution, Figure~\ref{fig:time_evo} shows the stellar and disk properties from $72$ to $112\,\mathrm{kyr}$ after sink particle formation. We identify the rotationally supported disk by selecting gas elements that satisfy both an azimuthal velocity criterion, $v_\phi > 0.7\,v_{\mathrm{Kep}}$, and a density threshold, $n_{\rm H} > 10^{9}\,\mathrm{cm}^{-3}$. We also consider the disk definition of \citet{Joos2012}, which requires $n_{\rm H} > 10^{9}\,\mathrm{cm}^{-3}$, $v_\phi > 2|v_r|$, $v_\phi > 2|v_z|$, and $\rho v_\phi^2/2 > 2P_{\rm th}$. The overall trends are robust to the choice of disk definition, with only minor quantitative differences between the two selections.

Over this interval, the stellar accretion rate remains quasi-steady at $\dot{M}_\star \sim 10^{-5}\,M_\odot\,\mathrm{yr}^{-1}$ despite highly anisotropic infall, varying by only a factor of a few on kiloyear timescales. Comparing $\dot{M}_\star$ with the mass inflow rate shown in Figure~\ref{fig:rho_r}, we find close agreement in both magnitude and temporal variability with the large-scale inflow $(30\text{--}1000\,\rm{au})$, which likewise remains relatively constant over time and radius. Together with the continued infall during depletion, this suggests that stellar accretion remains tied to the envelope supply despite large changes in disk mass.

In contrast, the disk mass, $M_{\rm disk}$, varies by up to two orders of magnitude. The disk remains in its higher-mass phase for $\sim20\,\mathrm{kyr}$ after the sink radius is reduced. Between $82$ and $91 \,\mathrm{kyr}$, it grows to $M_{\rm disk}\sim4\times10^{-3} \,M_\odot$, before declining by an order of magnitude within $\lesssim1 \, \mathrm{kyr}$. It does not rebuild its mass during the remainder of the simulation, although low-mass rotationally supported gas persists. During the higher-mass phase, $M_{\rm disk}/M_\star\sim10^{-3}$--$10^{-2}$, and the ratio decreases further after depletion.

Because the disk is not sharply separated from the envelope, we characterize its extent using $R_{\rm disk}$, the cylindrical radius enclosing $90\%$ of the identified disk mass. This radius typically ranges from $20$ to $80 \,\mathrm{au}$, with changes that do not closely track those in $M_{\rm disk}$. The disk therefore shows no simple relation between mass and size. Its variable extent is consistent with repeated perturbations by asymmetric infall, rather than a simple picture of an isolated disk spreading monotonically.

\subsection{Radial Structure of Disk and Envelope}
\label{sec:radial_structure}

\begin{figure*}
\centering
\includegraphics[width=\linewidth]{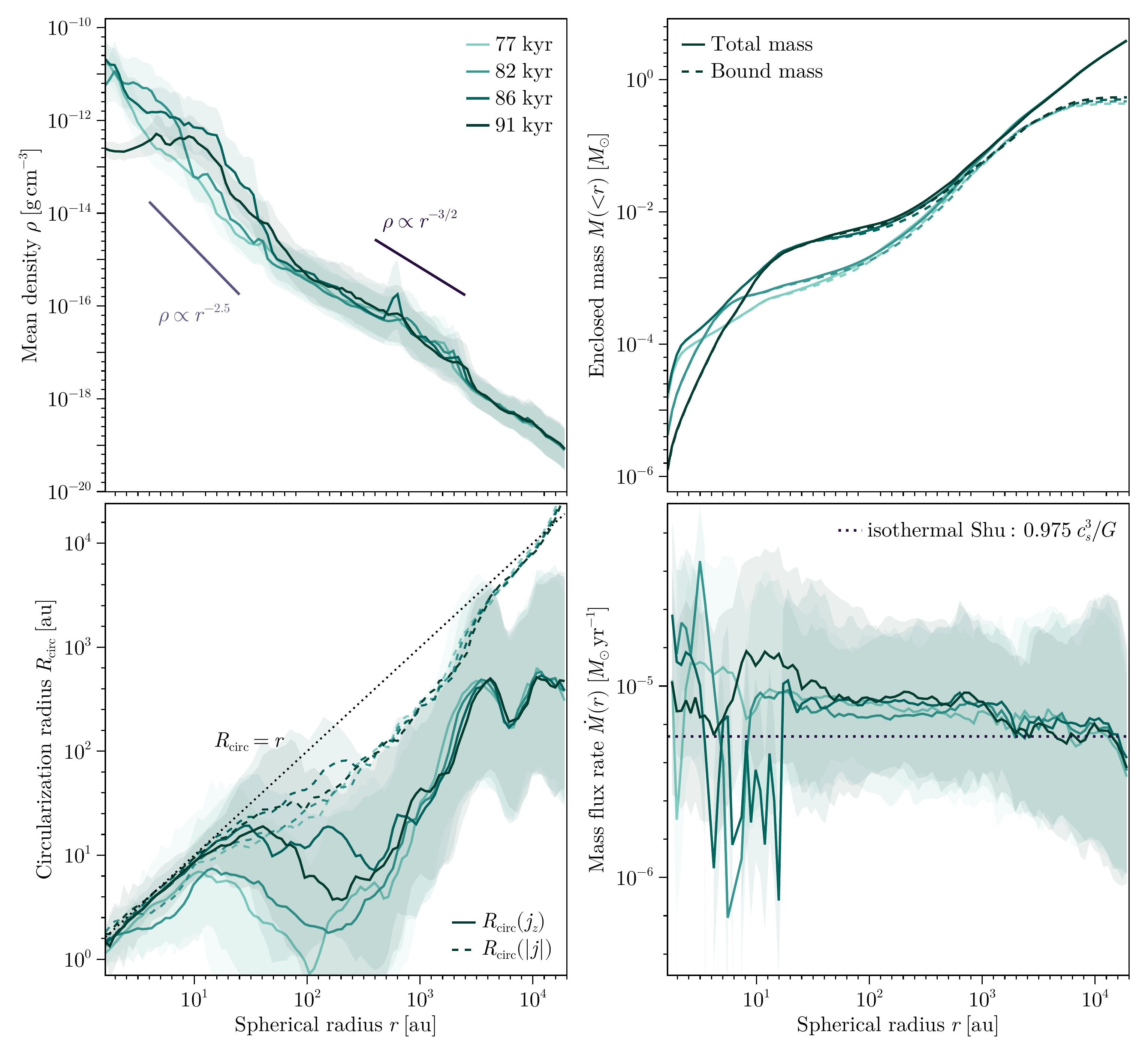}
\caption{Radial structure and angular momentum of the protostellar core at $t=77$, $82$, $86$, and $91\,\mathrm{kyr}$ after sink formation. Shading shows $1\sigma$ deviations where applicable. \textbf{Top left:} Mass-weighted density $\langle\rho\rangle_m(r)$ with $r^{-1.5}$ and $r^{-2.5}$ reference slopes (dashed). \textbf{Top right:} Total and gravitationally bound enclosed gas mass $M(<r)$. \textbf{Bottom left:} Circularization radii from the net disk-aligned angular momentum, $R_{\rm circ,z}=\langle j_z\rangle_m^2/(GM_\star)$ (solid), and from the mean squared total specific angular momentum, $R_{\rm circ,tot}=\langle|\mathbf{j}|^2\rangle_m/(GM_\star)$ (dashed). Quantities are mass-weighted averages in spherical shells centered on the sink, with $j_z$ measured along the instantaneous inner-disk angular momentum axis. The dotted line marks $R_{\rm circ}=r$. \textbf{Bottom right:} Net radial mass flux $\dot{M}_{\rm in}(r)=-\sum m v_r/\Delta r$ in spherical shells, positive for inflow. The dotted line shows $0.975\,\langle c_s\rangle_m^3/G$, with $\langle c_s\rangle_m$ the mass-weighted sound speed within $r\sim10^4\,\mathrm{au}$, averaged over the four epochs.}
\label{fig:rho_r}
\end{figure*}

Next, we examine the radial structure of the collapsing core at $t=77$, $82$, $86$, and $91 \,\mathrm{kyr}$. Figure~\ref{fig:rho_r} shows the mean density profile, mass distribution, and circularization radius of the gas as a function of spherical radius from the star.

Despite the non-spherical accretion geometry, the spherically averaged density follows a simple power-law decline over several orders of magnitude in radius. At envelope scales, the profile closely matches $\rho \propto r^{-3/2}$, whereas near the disk boundary it steepens to $\rho \propto r^{-2.5}$ (or steeper). 

Defining the envelope as gas gravitationally bound to the star, we find $M_{\rm env} \sim 0.4\,M_\odot$ within $\sim 10^4\,\mathrm{au}$, nearly constant across the four epochs, while the star has already grown to $M_\star \sim 0.8\,M_\odot$. The star therefore outweighs its bound envelope, but a substantial reservoir remains available for infall. The enclosed-mass curves between $\sim10$ and $200\,\mathrm{au}$ shift upward with time, consistent with continued collapse and redistribution through the inner envelope.

To characterize the angular momentum available for disk assembly, we compare two circularization scales,
\begin{align}
R_{\rm circ}(j_z)
&=\frac{\langle j_z\rangle_m^2}{GM_\star}, \\
R_{\rm circ}(|\mathbf{j}|)
&=\frac{\langle|\mathbf{j}|^2\rangle_m}{GM_\star},
\end{align}
where $j_z$ is measured along the instantaneous angular-momentum axis of the inner disk and $\langle\cdot\rangle_m$ denotes mass-weighted averages within spherical shells. The first quantity allows oppositely directed contributions to cancel before squaring, whereas the second retains the total angular-momentum amplitude without cancellation. These scales describe the instantaneous angular-momentum distribution, though subsequent torques, mixing, and reorientation can change where the gas ultimately settles.

Across the inner envelope ($10^{2}\lesssim r\lesssim10^{3}\,\mathrm{au}$), $R_{\rm circ}(j_z)$ remains well below the local radius and plateaus near $\sim20$--$30 \,\mathrm{au}$. Thus, the net disk-aligned angular momentum corresponds to a circularization scale comparable to the existing disk, despite the larger total angular-momentum amplitude. The separation between the two estimates is consistent with misaligned and oppositely rotating streams whose contributions do not combine into comparable coherent rotation about the disk axis. The decrease in $R_{\rm circ}(j_z)$ between approximately $10$ and $100 \,\mathrm{au}$ is likewise consistent with stronger cancellation or misalignment in the surrounding flow. Outside the disk, the dispersion in projected circularization scales reaches approximately one dex, reflecting substantial variation among gas elements within each shell.

While $R_{\rm circ}(|\mathbf{j}|)$ varies relatively little with time, $R_{\rm circ}(j_z)$ changes by approximately an order of magnitude and generally increases toward later epochs. This contrast suggests that the evolution primarily reflects changes in the coherence and orientation of the angular momentum rather than its total amplitude. In the inner disk, the approach toward $R_{\rm circ}(j_z)\approx r$ is consistent with increasingly coherent rotational support about the disk axis.

The net radial mass flux, $\dot{M}_{\rm in}(r) = -\sum m v_r / \Delta r$, varies by less than a factor of a few outside the disk and stays near $\sim 10^{-5}\,M_\odot\,\mathrm{yr}^{-1}$, within $\sim 0.3\,\mathrm{dex}$ of the isothermal collapse rate $0.975\,c_s^{3}/G$ \citep{Shu1977}. Within $\sim30 \,\mathrm{au}$, the radial mass flux varies by factors of a few to an order of magnitude, consistent with transient redistribution of gas within the disk. These variations exceed those in the stellar accretion rate (Figure~\ref{fig:time_evo}), although averaging the latter over $0.1\,\mathrm{kyr}$ suppresses its short-timescale variability.
 
The envelope inflow persists throughout the disk depletion episode, indicating that depletion is not caused by a decline in the large-scale mass supply. At the measured inflow rate, supplying $10^{-3} \, M_\odot$ takes only $\sim100 \, \mathrm{yr}$. Rebuilding the disk, however, requires that sufficient incoming material carry and retain the angular momentum needed for rotational support.

\subsection{Magnetic field structure}

\label{sec:magnetic_structure}

\begin{figure*}
\centering
\includegraphics[width=0.95\linewidth]{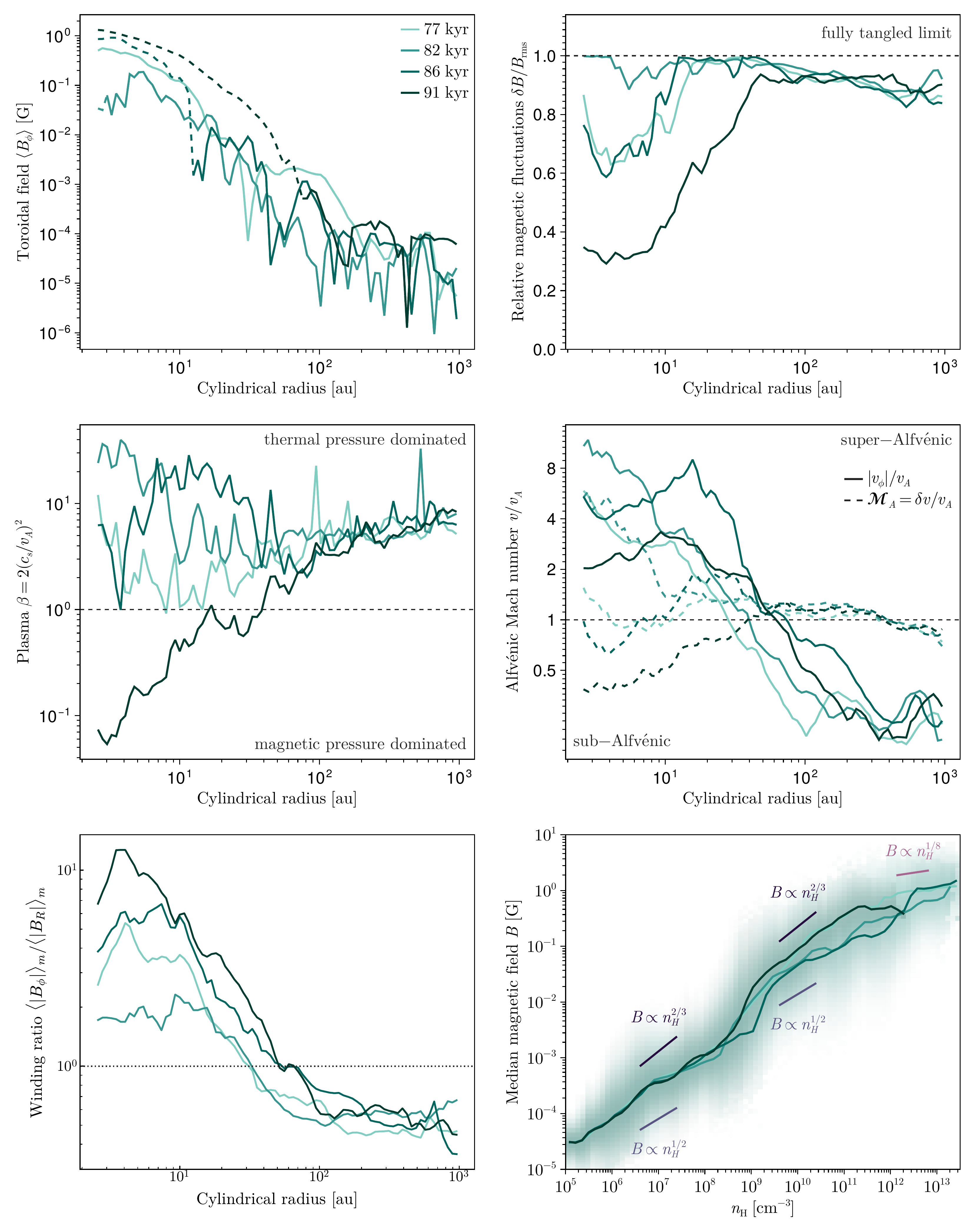}
\caption{Magnetic structure at $77$, $82$, $86$, and $91\,\mathrm{kyr}$.
\textbf{Top left:} Volume-weighted mean toroidal field $\langle B_\phi\rangle_V$ in cylindrical shells (solid/dashed: positive/negative polarity).
\textbf{Top right:} Relative magnetic fluctuations $\delta B/B_{\rm rms}$.
\textbf{Middle left:} Plasma $\beta$.
\textbf{Middle right:} Alfv\'en Mach numbers for rotation, $|v_\phi|/v_A$ (solid), and turbulence, $\mathcal{M}_{\rm A}$ (dashed).
\textbf{Bottom left:} Winding ratio, $\langle|B_\phi|\rangle_m/\langle|B_R|\rangle_m$.
\textbf{Bottom right:} Volume-weighted median magnetic field strength in logarithmic bins of $n_{\rm H}$, with interquartile shading and power-law guides ($B\propto n_{\rm H}^{1/2}$, $n_{\rm H}^{2/3}$, $n_{\rm H}^{1/8}$).}
\label{fig:mag}
\end{figure*}

The magnetic field structure closely follows the dynamical ordering of the envelope and the accretion flow. For these profiles, we determine the disk axis from the net angular momentum of disk material within $20\,{\rm au}$ of the sink. Figure~\ref{fig:mag} shows radial profiles of the magnetic properties at four representative epochs ($77$--$91\,\mathrm{kyr}$), computed in cylindrical shells with $+z$ aligned with the disk's net angular momentum, so that $B_\phi>0$ denotes a field wound in the direction of rotation. We define $B_{\rm rms}=\langle|\mathbf B|^2\rangle_V^{1/2}$ and the RMS magnetic fluctuation amplitude by $\delta B=\langle|\mathbf B-\langle\mathbf B\rangle_V|^2\rangle_V^{1/2}$. In the disk analysis, $R$ denotes cylindrical radius and $r$ denotes spherical radius. The sonic and Alfv\'en Mach numbers use the mass-weighted three-dimensional velocity dispersion $\sigma_{\rm 3D}$. The Alfv\'en Mach number uses the mass-weighted mean Alfv\'en speed within each annulus. Differential rotation winds the poloidal field into a dominant toroidal component, reaching $B_\phi\sim1\,\mathrm{G}$ in the inner disk. At later epochs this toroidal field extends to larger radii and reverses polarity relative to the earlier epochs.

During early disk assembly, the toroidal-to-radial field ratio is typically $\sim1$--$5$ in the inner disk, rising toward $\sim10$ at later epochs. Beyond $R\gtrsim100\,\mathrm{au}$, the ratio falls below unity, indicating that the radial field amplitude exceeds the toroidal amplitude.

The inner magnetic field becomes progressively more ordered. At earlier epochs ($\sim77$--$86\,\mathrm{kyr}$), relative magnetic fluctuations remain near unity ($\delta B/B_{\rm rms}\sim1$), the flow is trans- to super-Alfv\'enic ($\mathcal{M}_{\rm A}\gtrsim1$), and plasma $\beta\gtrsim1$, so thermal pressure is comparable to or greater than magnetic pressure. By $\sim91\,\mathrm{kyr}$, the relative magnetic fluctuations decrease, the flow becomes sub-Alfv\'enic, and $\beta$ falls below unity, marking a transition toward a more ordered, magnetically dominated inner disk.

The $B$--$n_{\rm H}$ panel in Figure~\ref{fig:mag} shows the volume-weighted median magnetic field strength within each density bin. In the diffuse envelope, the median field follows approximately $B\propto n_{\rm H}^{1/2}$ with modest scatter. Above $n_{\rm H}\sim10^{11}\,\mathrm{cm^{-3}}$, the relation flattens at every epoch shown, indicating weaker field amplification with increasing density in the inner disk. This behavior is consistent with magnetic flux redistribution relative to the gas, but can also arise from compression along field lines under flux freezing. Numerical diffusion may also contribute to magnetic transport (\S\ref{sec:caveats}).
\subsubsection{Turbulent Magnetic Transport}
\label{sec:turbulent_reconnection}

The limited toroidal-to-radial field ratio (Figure~\ref{fig:mag}, bottom left) and the flattened dense-gas $B$--$n_{\rm H}$ relation (Figure~\ref{fig:mag}, bottom right) suggest that magnetic flux is being redistributed relative to the gas. Both diagnostics are consistent with effective turbulent magnetic transport \citep{lazarian:1999.turbulent.reconnection,SantosLima2010,SantosLima2012,Joos2013}. We use a simple shear-slip balance to assess whether such transport could account for the modest winding ratios.

In the absence of magnetic diffusion, differential rotation generates a toroidal field from the radial field at a rate
\begin{equation}
\left|\frac{\partial B_\phi}{\partial t}\right|
\sim {R} \left |B_R \frac{\partial\Omega}{\partial R}\right|
=\frac{3}{2}\Omega_{\rm K}|B_R|,
\label{eq:winding}
\end{equation}
where the last equality assumes Keplerian rotation \citep{Konigl1989}. We model the competing transport as slip between neighboring field lines over a coherence scale $\ell=fR$, comparable to the disk thickness, where $f$ is a dimensionless fraction of the local radius. The slip speed is $v_{\rm slip}\sim\epsilon v_A$, with $\epsilon\sim\min(\mathcal{M}_{\rm A}^{2},1)$. This adopts the Mach-number scaling of turbulent reconnection for a fixed reconnection geometry \citep{lazarian:1999.turbulent.reconnection}. The slip time $\tau_{\rm slip}\sim\ell/v_{\rm slip}$ sets the relaxation rate $\sim|B_\phi|/\tau_{\rm slip}$, so a steady balance with Eq.~\ref{eq:winding} gives
\begin{equation}
\frac{|B_\phi|}{|B_R|}
\sim\frac{3}{2}\Omega_{\rm K}\tau_{\rm slip}
\sim\frac{3}{2}\left(\frac{\ell}{R}\right)
\left(\frac{v_K}{\epsilon v_A}\right).
\label{eq:bphi_br}
\end{equation}

Taking $v_K/v_A\sim2$--$10$, $\epsilon\sim1$, and $f\sim0.3$ gives $|B_\phi|/|B_R|\sim1$--$5$, comparable in order of magnitude to the winding ratios during disk assembly.

To compare this transport with the non-ideal terms, we estimate an effective diffusivity,
\begin{equation}
\begin{aligned}
\eta_{\rm eff}&\sim\ell v_{\rm slip}\sim fR\,\epsilon v_A\\
&\sim5\times10^{18}
\left(\frac{f}{0.3}\right)
\left(\frac{R}{10\,\mathrm{au}}\right)\\
&\quad\times\epsilon
\left(\frac{v_A}{1\,\mathrm{km\,s^{-1}}}\right)
\,\mathrm{cm^{2}\,s^{-1}},
\end{aligned}
\end{equation}
which is smaller than the characteristic Hall and ambipolar coefficients in the inner disk (\S\ref{sec:nonideal}).

Once $\mathcal{M}_{\rm A}$ falls below unity, the adopted prescription gives $\epsilon<1$, reducing the transport efficiency and providing a possible explanation for the stronger winding at later epochs. 

\subsection{Angular Momentum Transport: Maxwell and Reynolds Stresses}
\label{sec:stresses}

\begin{figure*}
    \includegraphics[width=\linewidth]{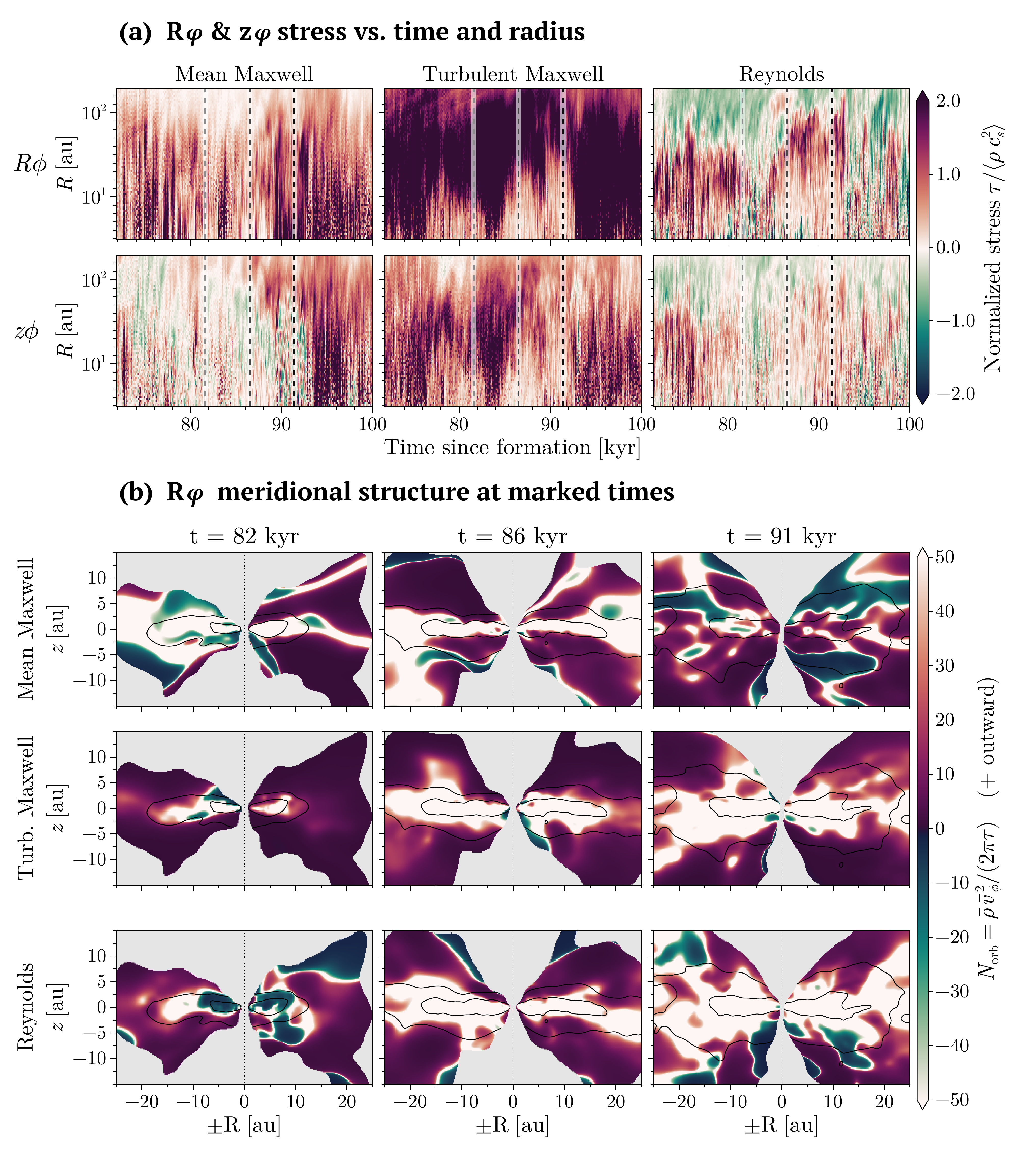}
\caption{
\textbf{(a)} Evolution in time and radius of the $R\phi$ (top) and $z\phi$ (bottom) stresses, normalized by the volume-averaged thermal pressure $\langle\rho c_s^2\rangle_V$, for the mean Maxwell, fluctuating Maxwell, and Reynolds contributions (columns). Positive values indicate outward radial transport of angular momentum ($R\phi$) and transport away from the midplane ($z\phi$). Stresses are evaluated in cylindrical annuli spanning $R\simeq3$--$200\,\mathrm{au}$ within $|z|<R$ over $72$--$100\,\mathrm{kyr}$ since sink formation. Dashed lines mark the snapshots in (b). \textbf{(b)} Meridional maps of $N_{\mathrm{orb}}=\langle\rho\rangle_V\langle v_\phi\rangle_m^2/(2\pi\tau_{R\phi})$ at $82$, $86$, and $91\,\mathrm{kyr}$ (columns) for the same three contributions (rows). For a stress varying over a scale $\sim R$, $|N_{\mathrm{orb}}|$ estimates the angular momentum transport time in orbital units, with the sign indicating transport direction as in (a). White denotes weak stress, near zero in (a) and $|N_{\mathrm{orb}}|\to\infty$ (negligible transport, of either sign) in (b). Black contours mark $n_{\mathrm{H}}=10^{10}$ and $10^{11}\,\mathrm{cm}^{-3}$; gray regions indicate insufficient particle sampling.}
    \label{fig:stress_rt}
\end{figure*}

To isolate the mechanisms that move angular momentum onto and within the disk, we analyze the $R\phi$ and $z\phi$ components of the Maxwell and Reynolds stresses in Figure~\ref{fig:stress_rt}. We separate the Maxwell stress into a mean-field contribution,
\begin{equation}
M_{i\phi,\mathrm{mean}} = -\frac{\langle B_i\rangle_V \langle B_\phi\rangle_V}{4\pi},
\label{eq:maxwell_mean}
\end{equation}
and a fluctuating (non-axisymmetric) contribution,
\begin{equation}
M_{i\phi,\mathrm{turb}} = -\frac{\langle\delta B_i\,\delta B_\phi\rangle_V}{4\pi},
\label{eq:maxwell_turb}
\end{equation}
alongside the Reynolds stress,
\begin{equation}
R_{i\phi} = \langle\rho\,\delta v_i\,\delta v_\phi\rangle_V,
\label{eq:reynolds}
\end{equation}
where $i\in\{R,z\}$.
 
Means and fluctuations are evaluated within cylindrical annuli divided into layers in $z/R$, with the cylindrical axis aligned with the disk's angular momentum. We use $\delta B_i=B_i-\langle B_i\rangle_V$ and $\delta v_i=v_i-\langle v_i\rangle_m$, and compute the stresses within each layer and then volume average over height. In particular, the mean Maxwell contribution averages the layer-wise mean-field products, avoiding cancellation of coherent fields that reverse across the midplane.

The $R\phi$ stresses are averaged over the full slab $|z|<R$. For $z\phi$, the two hemispheres are first treated separately and then combined as
\begin{align}
\alpha_{z\phi}^{\mathrm{out}}
= \frac{w_u\,\tau_{z\phi,u} - w_l\,\tau_{z\phi,l}}{\langle\rho c_s^2\rangle_V}&,\\
\qquad w_u + w_l = 1&,
\label{eq:zphi_out}
\end{align}
where $w_u$ and $w_l$ are the represented volume fractions of the upper and lower hemispheres. All stresses are normalized after averaging, using the thermal pressure $\langle\rho c_s^2\rangle_V$ averaged over the same region. Positive values therefore denote outward ($R\phi$) or away-from-the-midplane ($z\phi$) angular momentum transport. Negative values denote inward or toward-the-midplane transport.
 
Angular momentum transport during disk assembly varies strongly in space and time. The turbulent Maxwell $R\phi$ stress provides a persistent positive radial stress from $\sim72$ to $100\,\mathrm{kyr}$ across both the disk and the inner envelope, with $\alpha\sim10^{-1}$ in the inner disk and order-unity values near the outer boundary. The Reynolds $R\phi$ stress, by contrast, is highly episodic and changes sign with radius. Its amplitude peaks along a migrating ridge that we associate with the disk--envelope interface, where turbulent, infalling material strikes the rotating disk. Exterior to this interface $R_{R\phi}$ is predominantly negative, while interior to it the stress is positive. Within the disk, the weaker but still positive $R_{R\phi}$ and $M_{R\phi,\mathrm{turb}}$ continue to drive transport at lower amplitudes.

This stress profile is consistent with angular momentum redistribution at the disk--envelope interface, which could allow supplied material to settle inward without comparable radial expansion. Such transport may help explain how the disk accumulates mass while remaining compact, alongside the limited disk-aligned angular momentum available in the surrounding flow. The order-unity $\alpha$ at the interface should not be read as a Shakura--Sunyaev viscosity. It reflects localized streamer impact, shear, and coherent infall, together with large-scale magnetic structure, whereas transport in the inner disk is much weaker. More generally, the angular momentum removed locally depends on the divergence of the corresponding flux rather than on the stress amplitude alone, so the stresses identify the available transport channels without measuring their individual contributions to the accretion rate.

During assembly, $M_{R\phi,\mathrm{turb}}$ and $R_{R\phi}$ are comparable within the disk, while the mean Maxwell contributions remain weak, consistent with $\delta B/B_{\mathrm{rms}}\sim1$ and $\mathcal{M}_{\mathrm{A}}\gtrsim1$ (\S\ref{sec:magnetic_structure}). The fluctuating Maxwell stress is weaker vertically than radially, whereas the Reynolds stresses have comparable amplitudes in both directions.

To compare stress amplitudes with the local rotational support, the meridional maps in panel (b) show
\begin{equation}
N_{\mathrm{orb}} = \frac{\langle\rho\rangle_V\,\langle v_\phi\rangle_m^2}{2\pi\,\tau_{R\phi}},
\label{eq:norb}
\end{equation}
evaluated separately for each $R\phi$ stress component. For a characteristic stress-gradient scale comparable to $R$, the angular momentum removal time is approximately $t_{\mathrm{rem}}\sim\langle\rho\rangle_VR\langle v_\phi\rangle_m/|\tau_{R\phi}|$, so $|N_{\mathrm{orb}}|$ estimates $t_{\mathrm{rem}}/t_{\mathrm{orb}}$, while its sign indicates the transport direction, with $t_{\mathrm{orb}}=2\pi R/|\langle v_\phi\rangle_m|$. At $86\,\mathrm{kyr}$, $|N_{\rm orb}|$ exceeds $50$ over much of the midplane for all three contributions. By $91\,\mathrm{kyr}$, the midplane Reynolds and fluctuating Maxwell contributions remain weak, but the mean Maxwell contribution strengthens, with the angular momentum transport timescale falling to a few orbital periods in some regions.

This estimate is related to the conventional viscous time, $t_\nu\sim R^2/\nu$. If the radial stress is represented by a local viscosity, $\tau_{R\phi}=\rho\nu q\Omega$, where $q=-d\ln\Omega/d\ln R$, then $t_\nu/t_{\rm orb}\sim q|N_{\rm orb}|$, with $q=3/2$ for Keplerian rotation. Here we use $N_{\rm orb}$ as a characteristic stress-based transport time, since coherent magnetic stresses need not admit a local viscous description.

As magnetic coherence develops at $\sim91\,\mathrm{kyr}$, $\delta B/B_{\mathrm{rms}}$ and $\mathcal{M}_{\mathrm{A}}$ decline, and the mean Maxwell stresses strengthen both radially and vertically. The mean radial contribution dominates the dense midplane, where most of the disk mass resides. This spatial overlap, together with removal times of only a few orbits, identifies ordered magnetic transport as a plausible driver of depletion. The fluctuating Maxwell contribution remains substantial above and below the midplane.

Instabilities such as the magnetorotational instability (MRI) can also modify the fluctuating Maxwell stress and the inferred balance of angular-momentum transport. At $t=86\,\mathrm{kyr}$, the outwardly decreasing angular velocity and characteristic vertical MRI wavelengths that fit within much of the disk suggest potential MRI susceptibility \citep{BalbusHawley1991}. Most selected disk gas over $R\sim3$--$30\,\mathrm{au}$ also satisfies $v_{A,\phi}^{2}<2v_Kc_s$, below the approximate strong-toroidal-field suppression threshold, where $v_{A,\phi}=|B_\phi|/\sqrt{4\pi\rho}$ \citep{Das2018}. However, the characteristic MRI modes are underresolved in our simulations \citep{Hawley2013}.

\subsection{Estimated role of non-ideal MHD}
\label{sec:nonideal}

Given the strong magnetization within the disk and the expected low ionization fractions, non-ideal MHD effects may play an important role in regulating magnetic coupling and angular-momentum transport. We evaluate the Ohmic, Hall, and ambipolar diffusivities under the measured disk conditions using the same conductivity-based coefficients implemented in {\small STARFORGE}/{\small GIZMO} \citep{Filippova2026}, assuming a fixed grain size $a=0.1\,\mu\mathrm{m}$.

We find that the Ohmic resistivity reaches $\eta_{\rm O}\sim10^{20}$--$10^{21}\,\mathrm{cm^{2}\,s^{-1}}$ near the inner boundary and decreases to $\sim10^{13}$--$10^{15} \,\mathrm{cm^{2} \,s^{-1}}$ at larger radii. Hall and ambipolar coefficients span approximately $10^{20}$--$10^{22} \,\mathrm{cm^{2} \,s^{-1}}$, with Hall generally largest at the smallest radii and ambipolar diffusion becoming larger farther out. 

Taking $\Omega=(GM_\star/R^{3})^{1/2}$, we find $\eta_{\rm O}/(\Omega {R}^{2})\sim1$ near $R\sim 5\,\mathrm{au}$, declining to $10^{-5}$--$10^{-2}$ near $30\,\mathrm{au}$. Ohmic diffusion may therefore matter in the innermost gas, although it becomes weak on radial scales farther out. The corresponding $|\eta_{\rm H}|/(\Omega {R}^{2})$ and $\eta_{\rm A}/(\Omega {R}^{2})$ ratios are frequently of order unity or larger, suggesting that Hall drift and ambipolar diffusion could modify the magnetic field on orbital timescales.

To assess non-ideal effects on vertical scales, we compare the characteristic rates $\eta/H^2$ with the local orbital frequency $\Omega$. Here $H=\langle|z-\langle z\rangle_m|\rangle_m$ is the mass-weighted mean absolute height about the annular mass centroid, evaluated within $|z|<R$. Near $R\sim10 \,\mathrm{au}$, the coefficients give $\eta_{\rm O}/(\Omega H^2)\sim0.1$--$10$, $|\eta_{\rm H}|/(\Omega H^2)\sim10$--$100$, and $\eta_{\rm A}/(\Omega H^2)\sim 100$ across the four snapshots. Hall drift and ambipolar diffusion could therefore modify the vertical magnetic structure on dynamical timescales, while Ohmic diffusion is not uniformly negligible. The corresponding annular ambipolar Elsasser number, $\Lambda_{\rm A}=\langle v_{\rm A}^{2}\rangle_m/(\Omega\langle\eta_{\rm A}\rangle_m)$, is $\sim0.02$.



\section{Comparison with previous simulations}
\label{sec:simcompare}

\subsection{Comparison of disk masses and radii}
\label{sec:compare_nimhd}

Our disk radii ($\sim20$--$80\,\mathrm{au}$) broadly overlap those found in non-ideal MHD core-collapse and clump simulations \citep{Wurster2016, Hennebelle2020, Lebreuilly2021} and ideal-MHD cloud-fed simulations \citep{Kuffmeier2017, Kuffmeier2018, GranzowHolm2026}. Our disk is relatively compact and lies at the low-mass end of the cloud-fed models, with a characteristic mass of $M_{\rm disk}\sim10^{-3}\,M_\odot$.

\subsection{Turbulence and magnetic braking}
\label{sec:compare_reconnection}

Previous studies have emphasized how turbulence can weaken magnetic braking through changes in both field geometry and magnetic-flux distribution. \citet{Seifried2012, Seifried2013} emphasize disorder in the magnetic field and surrounding flow, which reduces the efficiency of coherent braking. \citet{SantosLima2012, SantosLima2013} emphasize turbulent reconnection and the redistribution of magnetic flux relative to the dense gas, while \citet{Joos2013} find contributions from both turbulent diffusivity and misalignment. Our results are consistent with aspects of these interpretations. Large magnetic fluctuations and weak mean Maxwell stresses during assembly support the importance of field disorder, while the limited winding and flattened dense-gas $B$--$n_{\rm H}$ relation are consistent with effective magnetic transport. These diagnostics do not, however, uniquely establish diffusion.

Magnetic disorder does not, however, guarantee weak angular-momentum transport. \citet{HeRicotti2025} find that cancellation between positive and negative contributions to $B_RB_\phi$ reduces magnetic braking in massive protostellar disks. Such cancellation depends on the correlation between the field components. Differential rotation can couple radial and toroidal field reversals, allowing their product to retain a consistent sign even when the mean radial field is small \citep{hopkins:forgedinfire2}. A disordered field can therefore sustain a substantial fluctuating Maxwell stress. In our simulation, fluctuating Maxwell stresses contribute during assembly, while disk depletion coincides with the strengthening of the mean Maxwell contribution as the inner field becomes more ordered.

\subsection{Disk survival in cloud-fed systems}
\label{sec:compare_survival}
Our environmental setting more closely resembles that of the GMC zoom-in simulations of \citet{Kuffmeier2017, Kuffmeier2018, GranzowHolm2026}, where disks remain connected to turbulent inflows from the surrounding cloud. In these systems, disk survival depends on the balance between the angular momentum supplied by continued infall and its removal by magnetic stresses. In \citet{Kuffmeier2017}, turbulence inherited from the cloud permits disk formation while magnetic stresses remove much of the angular momentum carried inward by the accretion flow. Our angular-momentum budget shows a similar competition. Around $100\,\mathrm{au}$, outward magnetic transport is comparable to inward advective transport. The common physical picture is therefore one in which environmental feeding and magnetic removal operate together throughout disk evolution.

The same competition is present in \citet{GranzowHolm2026}, whose disks retain more massive and extended rotating reservoirs despite broadly comparable accretion rates and toroidal field strengths. At comparable sink ages of approximately $100\,\mathrm{kyr}$, they retain disks with radii of $60$--$100\,\mathrm{au}$ and masses of order $10^{-2}\,M_\odot$. Their larger rotating reservoirs could reflect a greater supply of disk-aligned angular momentum, less efficient magnetic removal, or both.

The central physical comparison is therefore how the radial supply of disk-aligned angular momentum balances magnetic removal, and whether that balance permits the outer rotating reservoir to persist or rebuild.

\section{Caveats and limitations}
\label{sec:caveats}

Our simulation has several numerical and physical limitations, which we discuss below.

\textbf{Ideal MHD.} We evolve the MHD equations in the ideal limit. Our post-processed estimates (\S\ref{sec:nonideal}) suggest that non-ideal effects could matter on disk scales. A self-consistent treatment would likely change the disk mass, radius, and magnetization, and could shift the timing of field ordering and depletion.

\textbf{Sink treatment.} Accreted cells are removed together with their magnetic flux, which avoids the artificial flux accumulation that fixed inner boundaries can produce. The cost is that flux threading the inner disk may be reduced, weakening the stresses and magnetization there. The sink radius also changes over the run, from $\sim18\,\mathrm{au}$ early on to $1\,\mathrm{au}$ later, and either value can influence the resolved disk. Even so, the disk reaches $\beta\sim0.1$ (\S\ref{sec:magnetic_structure}) despite the removal of flux with accreted gas.

\textbf{Interchange arcs.} Both limitations above also bear on the interchange-like arcs at $10^{2}$--$10^{3}\,\mathrm{au}$ (\S\ref{sec:global_morph}).  Non-ideal effects could modify the field gradients, density contrasts, and morphology of the interchange structures. The sink treatment may also affect the detailed morphology within a few au of the protostar. Interchange structures nonetheless appear in non-ideal simulations \citep{krasnopolsky2012protostellar, MachidaBasu2025}, and interchange-like outward-moving structures have also been reported in cloud-fed non-ideal models \citep{Mayer2025a}. These examples show that non-ideal effects do not universally eliminate such structures, although their detailed morphology in our setup requires a self-consistent simulation.

\textbf{Numerical diffusion.} Finite resolution introduces numerical magnetic diffusion, which we cannot cleanly separate from physical turbulent transport. Our shear--slip estimate (\S\ref{sec:turbulent_reconnection}) relies on an assumed coherence scale and transport efficiency, so it tests whether the transport required to explain the field evolution is plausible to order of magnitude rather than measuring slip directly. The measured field--density relation can also be affected by advection and by changes in the gas sampled by each density bin. Resolution tests, flux budgets, and variations of the sink treatment are needed to separate these contributions, and we leave them to future work.

\textbf{Jets and radiation.} Protostellar jets and direct stellar radiation are omitted. We disable the sub-grid jet prescription so that any outflow arises from the resolved flow. At comparable particle masses, diffuse jet material is sampled by far fewer particles than dense infalling gas, and the launching region lies inside our sink, so we cannot capture jet launching and propagation. The absence of a resolved jet here therefore says little about whether this system would produce one. Radiation could affect disk temperatures, thickness, and magnetic coupling through both the intrinsic protostellar luminosity and accretion luminosity, $L_{\rm acc}\sim GM_\star\dot M_\star/R_\star$, particularly in the disk atmosphere and surface layers where heating can raise the temperature, ionization fraction, and scale height. The effect of omitted irradiation on the midplane temperature and disk depletion remains untested.

Finally, our study follows a single protostar in one turbulent realization of a $2\times10^{3}\,M_\odot$ cloud (\S\ref{sec:methods:ics}), so it cannot establish population-level outcomes. Extending the simulation to multiple stars and a range of initial conditions is a natural next step.

\section{Conclusions}
\label{sec:conc}
We have presented a high-resolution, multiscale ideal-MHD simulation connecting molecular-cloud collapse to a circumstellar disk resolved down to $\sim0.1\,\mathrm{au}$. Continued streamer supply accompanies a transition from a disordered disk to a more ordered magnetic state and a disk depletion episode. Our main findings are:

\begin{enumerate}
\item \textbf{Disk Formation and Stability:} A compact, rotationally supported disk forms with a characteristic radius of $\sim20$--$80\,\mathrm{au}$ and a mass ratio $M_{\rm disk}/M_\star\sim10^{-3}$--$10^{-2}$ during the higher-mass phase. Despite prominent spiral structure, the disk is far from local gravitational instability ($Q\gtrsim10$), supporting an interpretation in which the spirals are driven by infall.

\item \textbf{Streamer-Fed, Anisotropic Collapse:} Asymmetric streamers supply the disk at a roughly steady rate of $\sim10^{-5}\,M_\odot\,\mathrm{yr}^{-1}$, similar to the stellar accretion rate. The disk mass nevertheless varies by up to two orders of magnitude, indicating that stellar accretion remains tied to the larger-scale supply despite substantial changes in the disk reservoir.

\item \textbf{Magnetic Structure and Transport:} The toroidal-to-radial field ratio is modest during assembly and rises toward $\sim10$ at later epochs, while the dense-gas $B$--$n_{\rm H}$ relation flattens above $n_{\rm H}\sim10^{11}\,\mathrm{cm^{-3}}$. These diagnostics and the shear--slip estimate are consistent with effective magnetic transport.

\item \textbf{Changing Angular Momentum Transport:} During assembly, fluctuating Maxwell and Reynolds stresses are comparable within the disk, with the strongest stresses at streamer impacts on its boundary. Once the field becomes ordered, the mean Maxwell stress dominates the dense midplane, while fluctuating Maxwell stress remains substantial above and below it.

\item \textbf{Delayed Disk Depletion:} After a $\sim20\,\mathrm{kyr}$ higher-mass phase, the disk mass drops by an order of magnitude in $\lesssim1\,\mathrm{kyr}$. The strengthening mean Maxwell stress and short transport timescale in the mass-containing midplane make ordered magnetic transport a plausible driver. The disk does not return to its earlier mass over the remaining simulated interval. 
\end{enumerate}

\vspace{1em}
\begingroup
\let\internallinenumbers\relax
\begin{acknowledgments}
N.H.S. thanks NASA and acknowledges support through the Hubble Fellowship Program grant HST-HF2-51590.001, awarded by the Space Telescope Science Institute, which is operated by AURA, Inc., for NASA, under contract NAS5-26555. Support for PFH was provided by a Simons Investigator Grant. Simulations and analyses for this paper were performed on the Frontera supercomputer at the Texas Advanced Computing Center (TACC) under the allocation AST21010. The authors used OpenAI Codex to assist with manuscript editing, reference checking, and code development for data analysis and figure production. The authors take full responsibility for the accuracy and integrity of the final manuscript, analyses, and figures.
\end{acknowledgments}
\endgroup

\datastatement{The data supporting the plots in this article are available upon request to the authors.}

\bibliography{sample631}{}
\bibliographystyle{aasjournal}

\end{document}